\documentclass[12pt,draftcls,journal,onecolumn]{IEEEtran}
\usepackage{amsmath,amssymb,amsthm,array,booktabs,cite,etoolbox}
\newcommand{\papername}{An Infinite Family of Near-MDS Additive Codes Supporting $5$-Designs}
\usepackage[protrusion=true,expansion=false]{microtype}
\IfFileExists{needspace.sty}{\usepackage{needspace}}{\newcommand{\Needspace}[1]{\par}}
\usepackage[unicode,hidelinks]{hyperref}
\hypersetup{pdftitle={\papername},pdfauthor={Xiaoqiang Wang, Jing Qiu, Yaozong Zhang, Dabin Zheng},bookmarksnumbered=true}
\newcommand{\F}{\mathbb F}
\newcommand{\B}{\mathcal B}
\newcommand{\Bc}{\mathcal B^{\mathrm c}}
\newcommand{\cw}{\mathbf w}
\newcommand{\cy}{\mathbf y}
\newcommand{\T}{\mathsf T}
\DeclareMathOperator{\Tr}{Tr}
\DeclareMathOperator{\supp}{supp}
\DeclareMathOperator{\wt}{wt}
\DeclareMathOperator{\rank}{rank}
\DeclareMathOperator{\PGL}{PGL}
\newtheorem{theorem}{Theorem}
\newtheorem{lemma}[theorem]{Lemma}
\newtheorem{prop}[theorem]{Proposition}
\newtheorem{corollary}[theorem]{Corollary}
\theoremstyle{definition}
\newtheorem{example}[theorem]{Example}
\AtBeginEnvironment{theorem}{\Needspace{5\baselineskip}}
\AtBeginEnvironment{lemma}{\Needspace{4\baselineskip}}
\AtBeginEnvironment{prop}{\Needspace{4\baselineskip}}
\AtBeginEnvironment{corollary}{\Needspace{4\baselineskip}}
\AtBeginEnvironment{example}{\Needspace{5\baselineskip}}
\allowdisplaybreaks[1]
\begin{document}
\linespread{1.20}\selectfont
\title{\huge An Infinite Family of Near-MDS Additive Codes\\ Supporting $5$-Designs}
\author{Xiaoqiang~Wang, Jing~Qiu$^{*}$, Yaozong~Zhang, and Dabin~Zheng%
\thanks{Xiaoqiang Wang, Jing Qiu, and Dabin Zheng are with the Hubei Key Laboratory of Applied Mathematics, Faculty of Mathematics and Statistics, Hubei University, Wuhan 430062, China (e-mails: \href{mailto:waxiqq@163.com}{waxiqq@163.com}, \href{mailto:jingqiu0202@163.com}{jingqiu0202@163.com}, \href{mailto:dzheng@hubu.edu.cn}{dzheng@hubu.edu.cn}).}%
\thanks{Yaozong Zhang is with the School of Mathematical Sciences and LPMC, Nankai University, Tianjin 300071, China (e-mail: \href{mailto:zyzsdutms@163.com}{zyzsdutms@163.com}).}%
\thanks{$^{*}$Jing Qiu is the corresponding author.}}
\maketitle
\begin{abstract}
Let $q=2^m$, where $m\ge5$ is odd. We use polynomial evaluation to construct near-MDS additive codes over $\F_{q^2}$ with parameters $(q+1,(q^2)^{q-5},6)_{q^2}$. The distinct supports of their minimum-weight codewords form nontrivial simple $5$-$(q+1,6,(q-8)/2)$ designs. To the best of our knowledge, this is the first explicit infinite family of near-MDS additive codes of unbounded length whose distinct minimum supports form nontrivial simple $5$-designs. We determine the multiplicities of the minimum supports and their frequencies. The supports of multiplicity greater than one form a subdesign isomorphic to the Tang--Ding $4$-design. The minimum supports of the trace duals form the complementary designs, and complementary supports have equal multiplicities. These results yield the weight distributions of the codes and their trace duals.
\end{abstract}

\section{Introduction}\label{sec:intro}
The construction of $t$-designs from error-correcting codes is a problem of interest in both coding theory and combinatorial design theory. Assmus and Key~\cite{AK} and Ding and Tang~\cite{DTbook} give systematic accounts of the interplay between these two subjects. Several families of linear codes of unbounded length support nontrivial simple $t$-designs for $t=2,3,4$~\cite{DL,DT,TD,YZ}. As noted by Ding~\cite{Ding} and by Ding, Sun, and Yan~\cite{DSY}, relatively few nontrivial simple $5$-designs have been obtained from linear codes. Our objective is to construct a family of near-MDS additive codes of unbounded length over finite fields such that the distinct supports of the minimum-weight codewords of each code form a nontrivial simple $5$-design.

\subsection{Error-correcting codes and combinatorial designs}
Let $1\le t\le k\le v$. Let $X$ be a set of $v$ points and let $\B$ be a collection of $k$-subsets of $X$, called blocks. The pair $(X,\B)$ is a $t$-$(v,k,\lambda)$ design if every $t$-subset of $X$ is contained in exactly $\lambda$ blocks. A design is simple if it has no repeated blocks. A simple design is complete if its blocks are all the $k$-subsets of $X$. In this paper, we call a simple design nontrivial if its block set is a nonempty proper subset of the set of all $k$-subsets of $X$. A design with $\lambda=1$ is called a Steiner system and is denoted by $S(t,k,v)$. Counting the pairs consisting of a block and a $t$-subset of that block in two ways gives
\[
              |\B|\binom{k}{t}=\lambda\binom{v}{t}.
\]

The incidence matrix of a design generates a linear code over any finite field. Conversely, a code may yield a design whose points are the coordinate positions and whose blocks are the distinct supports of all codewords of a given weight. Let $C$ be a code with coordinate set $X$. For a codeword $\cw=(w_x)_{x\in X}$, define
\[
 \supp(\cw)=\{x\in X:w_x\ne0\},\qquad \wt(\cw)=|\supp(\cw)|.
\]
For each nonzero weight $k$ of $C$, let
\[
 \B_k(C)=\{\supp(\cw):\cw\in C,\ \wt(\cw)=k\}.
\]
If $(X,\B_k(C))$ is a $t$-design, we say that the codewords of weight $k$ in $C$ support this design. For more on the interplay between codes and designs, see the books by Assmus and Key~\cite{AK} and by Ding and Tang~\cite{DTbook}.

Ding, Sun, and Yan~\cite[Sec.~1.1]{DSY} describe three common methods for constructing $t$-designs from linear codes. First, the Assmus--Mattson theorem~\cite{AM} gives a sufficient condition in terms of the nonzero weights of the code and its dual. Tang, Ding, and Xiong~\cite{TDX} extended this theorem by studying the weight distributions of shortened and punctured codes. Second, if a permutation group preserving the collection of supports acts $t$-homogeneously on the coordinate set, then each $t$-subset is contained in the same number of blocks. Third, one may characterize the supports of a given weight and count those containing an arbitrary $t$-subset directly. We use the third method.

\subsection{2-designs, 3-designs, and 4-designs from linear codes}
Ding and Li~\cite{DL} constructed several families of $2$-designs and $3$-designs from linear codes. Ding and Tang~\cite{DT} obtained the first two infinite families of near-MDS codes supporting infinite families of $2$-designs and $3$-designs, respectively. In particular, the minimum-weight codewords of a family of BCH codes yielded the Steiner systems $S(3,4,3^s+1)$. Xu, Cao, and Qu~\cite{XCQ} and Heng and Wang~\cite{HW} obtained further $2$-designs and $3$-designs from almost MDS codes and near-MDS codes, respectively.

Ding, Tang, and Tonchev~\cite{DTT} constructed two families of cyclic codes of length $2^m+1$. For each nonzero weight, the set of supports is invariant under the projective general linear group $\PGL_2(2^m)$. The triply transitive action of this group on the projective line yields $3$-designs. Wang, Tang, and Ding~\cite{WTD} constructed infinite families of $3$-designs from one family of cyclic codes and two families of negacyclic codes and determined the weight distributions of the codes.

Tang and Ding~\cite{TD} obtained the first infinite family of $4$-designs supported by linear codes. Let $q=2^m$, where $m\ge5$ is odd. They proved that the minimum-weight codewords of a family of $[q+1,q-5,6]_q$ BCH codes support simple
\[
                  4\text{-}\left(q+1,6,\frac{q-8}{2}\right)
\]
designs. Yan and Zhou~\cite{YZ} further studied these codes and their duals. They proved that for odd $m\ge7$ the codewords of weight seven in these BCH codes also support $4$-designs. Baek and Kim~\cite{BK} constructed another family of near-MDS codes with the same code parameters and the same parameters for the designs supported by the minimum-weight codewords. Xiong~\cite{Xiong} used two families of $[q+1,q-8,8]_q$ cyclic codes to construct two families of simple
\[
             4\text{-}\left(q+1,8,\frac{q^2-10q+136}{24}\right)
\]
designs and proved that the two designs are nonisomorphic for odd $m\ge7$.

\subsection{5-designs from error-correcting codes}
For each integer $m\ge4$, Alltop~\cite{Alltop5} constructed a
\[
    5\text{-}\bigl(2^m+2,2^{m-1}+1,(2^{m-1}-3)(2^{m-2}-1)\bigr)
\]
design. Teirlinck~\cite{Teir} proved the existence of nontrivial simple $t$-designs for every positive integer $t$. Keevash's existence theorem~\cite{Kee} implies that Steiner systems $S(5,6,v)$ exist for all sufficiently large $v$ satisfying the necessary divisibility conditions. To construct a $5$-design from a code, one must also exhibit a code and show that the distinct supports of all its codewords of a given weight form the required block set.

Two classical $5$-designs arise from the Golay codes, as discussed by Assmus and Key~\cite{AK} and Ding~\cite{Ding}. The minimum-weight codewords of the extended ternary $[12,6,6]_3$ Golay code and the extended binary $[24,12,8]_2$ Golay code support the Steiner systems $S(5,6,12)$ and $S(5,8,24)$, respectively. Pless~\cite{Pless} obtained several $5$-designs from ternary symmetry codes.

Another source of examples is the class of extremal doubly even self-dual binary codes. If an extremal doubly even self-dual $[24r,12r,4r+4]_2$ code exists, the Assmus--Mattson theorem~\cite{AM} implies that its minimum-weight codewords support a $5$-design. Horiguchi, Miezaki, and Nakasora~\cite{HMN} studied the strengths of these designs. Zhang~\cite{Zhang} proved that such codes do not exist for $r\ge154$, so the code lengths in this construction are bounded.

Ding~\cite{Ding} viewed the generator matrices of known linear codes as matrices over extension fields and obtained eight $5$-designs from the resulting lifted codes. Six have $24$ points and two have $18$ points. In their study of the support designs of lifted codes, Ding, Sun, and Yan~\cite[Sec.~1.4]{DSY} noted that at the time no infinite family of linear codes was known to support an infinite family of nontrivial simple $5$-designs.

\subsection{Motivation and main results}
Let $p$ be a prime and $s$ a positive integer. We write $\F_{p^s}$ for the field with $p^s$ elements. It has characteristic $p$ and prime subfield $\F_p$. An additive code over $\F_{p^s}$ is an additive subgroup of $\F_{p^s}^{\,n}$. Such a code is an $\F_p$-linear space, but it need not be closed under multiplication by all elements of $\F_{p^s}$. Huffman~\cite{Huff} studied codes over extension fields that are linear over a specified subfield. Bhunia et al.~\cite{BDFV} used additive characters to study orthogonality and duality for additive codes over finite fields.

Kim and Pless~\cite{KP} established an Assmus--Mattson type theorem for additive codes over $\F_4$ and studied the $(12,2^{12},6)_4$ Dodecacode. Counting one block for each codeword of weight six gives a $5$-$(12,6,3)$ design with repeated blocks. The multiplicity counts of de la Cruz et al.~\cite[Sec.~5]{Cruz} give $378$ supports of multiplicity one and six of multiplicity three. A five-subset in a support of multiplicity three lies in no other support. Every other five-subset lies in three distinct supports. Thus counting each support only once does not give a $5$-design. Morales and Tanaka~\cite{MT} generalized Assmus--Mattson type results to commutative association schemes.

For a linear code, the number of codewords with any given minimum support is one less than the size of the alphabet field. Thus counting minimum-weight codewords and counting their distinct supports differ by a constant factor. In an additive code, minimum supports can have different multiplicities. To obtain a simple $5$-design, we must show that every five-subset lies in the same number of \emph{distinct} supports.

To this end, we use the polynomial representation of the codes to determine which six-subsets are minimum supports, without prescribing the blocks of a design in advance.
Let $q=2^m$, where $m\ge5$ is odd. We add three terms with restricted coefficients to a polynomial of degree at most $q-7$, evaluate the resulting polynomial at all elements of $\F_q$, and append one coordinate. This gives an additive code $C$ over $\F_{q^2}$ with parameters $(q+1,(q^2)^{q-5},6)_{q^2}$. We show that a six-subset is a minimum support if and only if the formal derivative of an associated polynomial has a projective root. Using this characterization, we prove that any five coordinate positions can be extended to a minimum support in exactly $(q-8)/2$ ways. Hence $C$ supports a nontrivial simple
\[
                   5\text{-}\left(q+1,6,\frac{q-8}{2}\right)
\]
design.

The trace dual of $C$ has minimum distance $q-5$ (Theorem~\ref{thm:dual}). Thus $C$ and its trace dual both have Singleton defect one. Since their dimensions in alphabet symbols are the integers $q-5$ and $6$, both codes are near-MDS by de la Cruz et al.~\cite[Thm.~4.5]{Cruz}.

To the best of our knowledge, this is the first explicit infinite family of near-MDS additive codes of unbounded length whose distinct minimum supports form nontrivial simple $5$-designs. By Theorem~\ref{thm:main}, as $m$ runs through $5,7,9,\ldots$, the length $2^m+1$ grows without bound while the minimum distance remains six. The resulting $5$-designs all have block size six. Since their numbers of points are distinct, they are pairwise nonisomorphic. For $q=32$, the parameters $5$-$(33,6,12)$ already appear in the DISCRETA tables~\cite{Bay}.

In our construction every five-subset lies in exactly $(q-8)/2$ distinct minimum supports, yet the number of minimum-weight codewords covering it takes four different values. Theorem~\ref{thm:mult} and Corollary~\ref{cor:weighted} give the distributions of the support multiplicities and the coverage counts, respectively. The minimum supports of multiplicity greater than one form a subdesign isomorphic to the $4$-design of Tang and Ding~\cite{TD} (Corollary~\ref{cor:TD}). For additive codes of integral dimension whose Singleton defect and dual Singleton defect are both one, de la Cruz et al.~\cite[Thms.~3.6 and~5.3]{Cruz} obtained general results on weight distributions and complementary minimum supports. We determine the number of minimum-weight codewords for our family and use the matrix representation to derive the trace dual, the parameters of the complementary design, and the weight distributions of both codes.

Section~\ref{sec:pre} gives the preliminaries. Section~\ref{sec:code} constructs the additive code $C$, proves that its minimum-weight codewords support a $5$-design, and characterizes the codes in the family under consideration that have this property. Section~\ref{sec:dual} treats support multiplicities, the number of codewords covering each five-subset, the support design of the trace dual, and the weight distributions of the two codes. Section~\ref{sec:end} concludes the paper.

\section{Preliminaries}\label{sec:pre}
Hereafter, let $m\ge5$ be an odd integer, $q=2^m$, and $Q=q^2$. The three fields used in our construction all have characteristic two and satisfy
\[
 \F_2\subsetneq\F_q=\F_{2^m}\subsetneq\F_{q^2}=\F_{2^{2m}}.
\]
The coordinate set is $X=\F_q\cup\{\infty\}$, so the code length is $n=|X|=q+1$. We use the basic properties of finite fields given by Lidl and Niederreiter~\cite[Ch.~2]{LN}. Let $\Tr(z)=\sum_{i=0}^{m-1}z^{2^i}$ denote the trace from $\F_q$ to $\F_2$. Since $q\equiv2\pmod3$, the group $\F_q^\times$ has no element of order three. Hence $Z^2+Z+1$ is irreducible over $\F_q$. Fix a root $\theta\in \F_{q^2}$. Then
\[
        \theta^3=1,\qquad \theta^q=\theta^2=\theta+1,\qquad
        \F_{q^2}=\F_q\oplus\theta \F_q .
\]

\subsection{Additive codes and trace duality}
Fix an ordering of the elements of $\F_q$ and place $\infty$ last. For each $t\in X$, choose a symbol $w_t\in\F_{q^2}$. This gives a vector of length $q+1$,
\[
 \cw=(w_t)_{t\in X}=\bigl((w_t)_{t\in\F_q},\,w_\infty\bigr)\in\F_{q^2}^{\,q+1}.
\]
Here $t$ labels a coordinate position and $w_t$ is the symbol in that position.

An additive code $E$ of length $q+1$ over $\F_{q^2}$ is an additive subgroup of $\F_{q^2}^{\,q+1}$. Since $\F_{q^2}$ has characteristic two, this is equivalent to $E$ being an $\F_2$-linear subspace of $\F_{q^2}^{\,q+1}$. For any positive divisor $s$ of $2m$, we say that $E$ is $\F_{2^s}$-linear if $\beta E\subseteq E$ for every $\beta\in\F_{2^s}$. We use $(n,M,d)_Q$ for the parameters of a code with length $n$, size $M$ and minimum Hamming distance $d$ over an alphabet of size $Q$. For an additive code, $d$ equals its minimum nonzero weight. In the expression $\cw=\mathbf u+\theta\mathbf v$ with $\mathbf u,\mathbf v\in \F_q^{\,q+1}$, the entries $u_t,v_t$ represent a single symbol. Thus
\[
 \supp(\cw)=\{t\in X:w_t\ne0\}=\supp(\mathbf u)\cup\supp(\mathbf v),
 \qquad \wt(\cw)=|\supp(\cw)|.
\]

We use trace duality over the prime field $\F_2$ as in Huffman~\cite{Huff}.
Put $\Tr_{\F_{q^2}/\F_q}(x)=x+x^q$ and $\Tr_{\F_{q^2}/\F_2}=\Tr\circ\Tr_{\F_{q^2}/\F_q}$. For $\cw,\cy\in \F_{q^2}^{\,q+1}$ the trace pairing and the trace dual of $E$ are defined by
\begin{equation}\label{eq:trdual}
 \begin{aligned}
 \langle\cw,\cy\rangle_{\rm tr}
   &=\Tr_{\F_{q^2}/\F_2}\left(\sum_{t\in X} w_t y_t\right),\\
 E^{\perp_{\rm tr}}
   &=\{\cy\in \F_{q^2}^{\,q+1}:\langle\cw,\cy\rangle_{\rm tr}=0\ \text{for all }\cw\in E\}.
 \end{aligned}
\end{equation}
If $\cw\ne0$, choose a position $t$ with $w_t\ne0$ and put $y_t=\theta/w_t$ and $y_x=0$ for $x\ne t$. Since $\theta+\theta^q=1$ and $m$ is odd,
\[
 \langle\cw,\cy\rangle_{\rm tr}=\Tr(\theta+\theta^q)=\Tr(1)=1.
\]
The pairing is therefore nondegenerate. It identifies the ambient space with its binary dual space, so
\[
 \dim_{\F_2}E^{\perp_{\rm tr}}=2mn-\dim_{\F_2}E.
\]
Symmetry gives $E\subseteq(E^{\perp_{\rm tr}})^{\perp_{\rm tr}}$. Applying the dimension formula twice shows that the two spaces have equal dimension. Hence
\[
        |E|\,|E^{\perp_{\rm tr}}|=Q^n,\qquad
        (E^{\perp_{\rm tr}})^{\perp_{\rm tr}}=E .
\]

\subsection{Support designs and multiplicities}
For $0\le w\le n$, write
\[
 A_w(E)=|\{\cw\in E:\wt(\cw)=w\}|,\qquad
 \B_w(E)=\{\supp(\cw):\cw\in E,\ \wt(\cw)=w\}.
\]
For $S\in\B_w(E)$, let $\mu_E(S)$ be the number of words with support $S$. Then
\begin{equation}\label{eq:count}
 A_w(E)=\sum_{S\in\B_w(E)}\mu_E(S).
\end{equation}
Suppose $(X,\B_w(E))$ is a simple $t$-$(n,w,\lambda)$ design. For $0\le i\le t$, fix an $i$-subset $I$ and denote by $\lambda_i$ the number of blocks containing $I$. Following the standard counting argument in~\cite{AK,DTbook}, count pairs $(T,S)$ with $I\subseteq T\subseteq S$, $|T|=t$, and $S\in\B_w(E)$. Choosing $T$ first gives $\binom{n-i}{t-i}$ choices, each with $\lambda$ blocks. Choosing $S$ first gives $\lambda_i$ choices, each with $\binom{w-i}{t-i}$ possible sets $T$. Hence
\begin{equation}\label{eq:indices}
 \lambda_i=\lambda\binom{n-i}{t-i}\bigg/\binom{w-i}{t-i}.
\end{equation}
Suppose that $E$ is an $\F_{q^2}$-linear code of minimum distance $d$. If $\cw,\cy\in E$ have the same support $S$ of size $d$, then for any $t\in S$ we have
\[
 \supp\!\left(\cw-\frac{w_t}{y_t}\cy\right)\subseteq S\setminus\{t\},
 \qquad \wt\!\left(\cw-\frac{w_t}{y_t}\cy\right)\le d-1 .
\]
The vector in parentheses belongs to $E$ and hence must be zero. Thus $\cw$ is a nonzero multiple of $\cy$, and each $S\in\B_d(E)$ has multiplicity $Q-1$. For an additive code, multiplication by $w_t/y_t$ need not preserve $E$, so this elimination argument need not apply.

\subsection{A necessary condition for minimum supports of linear codes}
\begin{lemma}\label{lem:div}
Suppose that the distinct minimum supports of a linear code over a field form a $5$-$(v,6,\lambda)$ design with $\lambda>0$. Then
\begin{equation}\label{eq:div}
             \lambda+1\mid v-4.
\end{equation}
\end{lemma}
\begin{proof}
Write $h_x$ for column $x$ of a parity-check matrix. Since the minimum supports have size six, the minimum distance is six. A dependence among at most five columns, extended by zeros in all other positions, would give a nonzero word of weight at most five. Thus every five columns are independent. For a fixed five-subset $T$, put
\[
 L(T)=\{x:h_x\in\operatorname{span}\{h_t:t\in T\}\}.
\]
For $x\notin T$, membership in $L(T)$ gives unique coefficients such that
\[
 h_x=\sum_{t\in T}\alpha_t h_t .
\]
If some $\alpha_t$ were zero, this relation would involve at most five columns. Thus every coefficient is nonzero, and the relation gives a word of support exactly $T\cup\{x\}$. Conversely, any word with this support gives the displayed relation by solving for $h_x$. It follows that $|L(T)|=5+\lambda$.

For any five-subset $T'\subseteq L(T)$, its five columns are independent and lie in the five-dimensional space spanned by the columns indexed by $T$. The two spans coincide, so $L(T')=L(T)$. Thus each five-subset belongs to exactly one of the distinct sets $L(T)$, which form a $5$-$(v,5+\lambda,1)$ design. Fix a four-subset $I$. Each set $L(T)$ containing $I$ contributes $\lambda+1$ choices for the fifth point, and these choices partition the points outside $I$. Hence
\[
             (v-4)=(\lambda+1)\,|\{L(T): I\subseteq L(T)\}|.
\]
This is also~\eqref{eq:indices} for $i=4$, and proves~\eqref{eq:div}.
\end{proof}

\section{A Family of Additive Codes Supporting 5-Designs}\label{sec:code}
We index the first $q$ coordinates by the elements of $\F_q$ and the last coordinate by $\infty$. The construction has two steps. First, we choose a polynomial of degree at most $q-7$ with arbitrary coefficients in $\F_{q^2}$. We then add three terms of higher degree. We restrict their coefficients so that a six-subset is a minimum support precisely when a certain quadratic equation has a solution over $\F_q$, with the convention at infinity given below.

\subsection{Polynomial evaluation and code parameters}\label{sec:add}
Choose $a_0,\ldots,a_{q-7}$ independently in $\F_{q^2}$ and put
\[
                  f(x)=\sum_{i=0}^{q-7}a_i x^i .
\]
Choose $r,s\in \F_q$ and $e\in\F_2$ with $\Tr(s)=0$, and set
\begin{equation}\label{eq:poly}
 g(x)=f(x)+\theta e x^{q-6}+(s+\theta r)x^{q-4}+r x^{q-2}.
\end{equation}
Evaluate $g(x)$ at all elements of $\F_q$. For the coordinate at $\infty$, take the coefficient $a_{q-7}$ of $x^{q-7}$ in $f(x)$. The resulting word is
\[
                \cw(g)=\bigl((g(t))_{t\in \F_q},\,a_{q-7}\bigr).
\]
Varying the coefficients gives the code of length $q+1$ defined by
\begin{equation}\label{eq:C}
 C=\bigl\{\cw(g):a_0,\ldots,a_{q-7}\in \F_{q^2},\ r,s\in \F_q,\ \Tr(s)=0,\ e\in\F_2\bigr\}.
\end{equation}

For example, when $q=32$, the coefficients $a_0,\ldots,a_{25}$ are arbitrary elements of $\F_{1024}$. The three additional terms have degrees $26,28,30$. Taking $f(x)=x^{25}$, $r=e=1$ and $s=0$ gives
\[
 g(x)=x^{25}+\theta x^{26}+\theta x^{28}+x^{30}.
\]
Since $g(0)=g(1)=0$ and $a_{25}=1$, the entries at $0,1,\infty$ are $0,0,1$, respectively.

\begin{prop}\label{prop:scalars}
The code $C$ is additive over $\F_{q^2}$ and satisfies
\[
 |C|=Q^{q-5},\qquad \dim_{\F_2}C=2m(q-5).
\]
The scalars that preserve $C$ are precisely the elements of $\F_2$, that is,
\begin{equation}\label{eq:scalars}
       \{\beta\in \F_{q^2}:\beta C\subseteq C\}=\F_2.
\end{equation}
In particular, $C$ is not $\F_q$-linear.
\end{prop}
\begin{proof}
For $i=1,2$, let $g_i$ be given by~\eqref{eq:poly} with parameters $f_i,r_i,s_i,e_i$. Since
\[
 \Tr(s_1+s_2)=\Tr(s_1)+\Tr(s_2)=0,\qquad e_1+e_2\in\F_2,
\]
the parameters $f_1+f_2,r_1+r_2,s_1+s_2,e_1+e_2$ satisfy the same restrictions. Both evaluation and extraction of the coefficient of $x^{q-7}$ preserve addition. Thus
\[
        \cw(g_1)+\cw(g_2)=\cw(g_1+g_2)\in C .
\]
Setting all parameters to zero gives the zero word. Since $\F_{q^2}$ has characteristic two, $C$ is an $\F_2$-linear subspace.

If $\cw(g_1)=\cw(g_2)$, then $g_1-g_2$ is zero at all $q$ elements of $\F_q$. As $\deg(g_i)\le q-2$, we have $g_1=g_2$. Comparing the coefficients of $x^{q-2},x^{q-4},x^{q-6}$ in turn gives $r_1=r_2$, $s_1=s_2$ and $e_1=e_2$. The remaining coefficients give $f_1=f_2$. Thus distinct parameter tuples give distinct words.

Since $m$ is odd, $\Tr(1)=1$. Hence $\Tr:\F_q\to\F_2$ is onto and $|\ker\Tr|=q/2$. The polynomial $f$ has $q-6$ free coefficients, and the numbers of choices for $r,s,e$ are $q,q/2,2$, respectively. Therefore
\[
 \begin{aligned}
 |C|&=Q^{q-6}\cdot q\cdot(q/2)\cdot 2=Q^{q-5},\\
 \dim_{\F_2}C&=\log_2 |C|=2m(q-5).
 \end{aligned}
\]

Take $f=0$, $r=s=0$ and $e=1$, giving $g_*(x)=\theta x^{q-6}$. If $\beta C\subseteq C$, then $\beta\cw(g_*)\in C$. A polynomial of degree less than $q$ is uniquely determined by its values on $\F_q$, so the polynomial for this word must be $\beta\theta x^{q-6}$. The coefficient of $x^{q-6}$ in~\eqref{eq:poly} then gives
\[
            \beta\theta\in\{0,\theta\},\qquad \beta\in\F_2 .
\]
Conversely, multiplication by either $0$ or $1$ preserves $C$. In particular, for any $\beta\in \F_q\setminus\F_2$ we have $\cw(g_*)\in C$ and $\beta\cw(g_*)\notin C$. Thus $C$ is not $\F_q$-linear.
\end{proof}

\subsection{Matrix representation and a lower bound on the minimum distance}\label{sec:matrix}
To decide whether a given set of coordinates supports a nonzero word, we express the coefficient restrictions in~\eqref{eq:poly} in matrix form. For $t\in \F_q$, let
\begin{equation}\label{eq:H}
 h(t)=(1,t,t^2,t^3,t^4,t^5,t^6)^{\T},\qquad
 h(\infty)=(0,0,0,0,0,0,1)^{\T}.
\end{equation}
Put $H=(h(t))_{t\in X}$. For $S\subseteq X$, let $H_S$ consist of the columns indexed by $S$, and let $\cw_S$ be the restriction of $\cw$ to $S$.

\begin{lemma}\label{lem:matrix}
A word $\cw\in \F_{q^2}^{\,q+1}$ belongs to $C$ if and only if there exist $r,s\in \F_q$ and $e\in\F_2$ such that $\Tr(s)=0$ and
\begin{equation}\label{eq:syndrome}
   \cw H^{\T}=(0,r,0,s+\theta r,0,\theta e,0)=:\sigma(r,s,e).
\end{equation}
In this case $r,s,e$ are the parameters in~\eqref{eq:poly}.
\end{lemma}
\begin{proof}
Given $\cw\in\F_{q^2}^{\,q+1}$, first consider its $q$ finite coordinates. Put
\[
 P(x)=\sum_{t\in\F_q}w_t\bigl(1-(x-t)^{q-1}\bigr)
     =\sum_{i=0}^{q-1}b_i x^i\in\F_{q^2}[x].
\]
The factor in parentheses is one at $x=t$ and zero at every $x\in\F_q\setminus\{t\}$, since $(x-t)^{q-1}=1$ there. Thus $P(t)=w_t$. The difference of two such polynomials of degree less than $q$ has $q$ roots and must be zero. This proves uniqueness. For $0\le j\le6$, we obtain
\begin{equation}\label{eq:moment}
 \sum_{t\in \F_q}t^jw_t
 =\sum_{i=0}^{q-1}b_i\sum_{t\in \F_q}t^{i+j}
 =b_{q-1-j}.
\end{equation}
To see the last equality, set $k=i+j$ and take $t^0=1$ for all $t$. For $k=0$ the inner sum is $q\cdot1=0$. For $k>0$, choose a generator $\xi$ of $\F_q^\times$. Summing a geometric progression gives
\[
 \sum_{t\in\F_q} t^k
  =\sum_{\ell=0}^{q-2}(\xi^k)^\ell
  =\begin{cases}
        1,&q-1\mid k,\\
        0,&q-1\nmid k.
    \end{cases}
\]
Indeed, if $\xi^k=1$, the sum is $(q-1)\cdot1=1$. Otherwise the numerator $\xi^{k(q-1)}-1$ is zero and the denominator $\xi^k-1$ is nonzero. Since $0\le i+j\le q+5<2(q-1)$, only $i=q-1-j$ contributes to~\eqref{eq:moment}.

Combining~\eqref{eq:H} and~\eqref{eq:moment} gives
\[
 \cw H^{\T}
 =\bigl(b_{q-1},b_{q-2},b_{q-3},b_{q-4},b_{q-5},b_{q-6},b_{q-7}+w_\infty\bigr).
\]
If $\cw=\cw(g)\in C$, then $P=g$ and $w_\infty=a_{q-7}=b_{q-7}$, which gives~\eqref{eq:syndrome}. Conversely, if~\eqref{eq:syndrome} holds, comparing entries gives
\[
 \begin{aligned}
 b_{q-1}=b_{q-3}=b_{q-5}&=0,\qquad w_\infty=b_{q-7},\\
 b_{q-2}=r,\qquad b_{q-4}&=s+\theta r,\qquad b_{q-6}=\theta e.
 \end{aligned}
\]
Taking $f(x)=\sum_{i=0}^{q-7}b_ix^i$ gives $P$ in the form~\eqref{eq:poly}, so $\cw\in C$.
\end{proof}

Equation~\eqref{eq:moment} explains the choice of the three exponents. Numbering the rows of $H$ from $0$ to $6$, the degrees $q-2,q-4,q-6$ correspond to rows $1,3,5$, respectively. In characteristic two, the coefficients of degrees $1,3,5$ determine the formal derivative of a polynomial of degree at most six. We use this fact below to characterize supports of size six.

To study how the range of $e$ affects the minimum distance and the supports, let $L$ be an $\F_2$-subspace of $\F_q$. Denote by $C(L)$ the additive code obtained by replacing $e\in\F_2$ in~\eqref{eq:C} with $e\in L$ and keeping all other conditions unchanged. Then
\[
      C(\{0\})\subseteq C(L)\subseteq C(\F_q),\qquad C(\F_2)=C.
\]
In $C(\{0\})$ we require $e=0$, whereas in $C(\F_q)$ we allow $e$ to range over all of $\F_q$. Lemma~\ref{lem:matrix} holds for $C(L)$ with $e\in L$ in place of $e\in\F_2$.

We first verify the independence of any seven columns of $H$ over $\F_{q^2}$. For distinct finite points $t_1,\ldots,t_7$, the Vandermonde determinant gives
\[
   \det(h(t_1),\ldots,h(t_7))=\prod_{1\le i<j\le7}(t_j-t_i)\ne0 .
\]
If the last column is $h(\infty)$, expansion along that column gives $\prod_{1\le i<j\le6}(t_j-t_i)\ne0$. Any set of fewer than seven columns extends to a set of seven columns. Thus $\rank H_S=\min\{|S|,7\}$ for every $S\subseteq X$.

\Needspace{6\baselineskip}
For a five-subset $T\subset X$, write
\begin{equation}\label{eq:g}
             g_T(Z)=\prod_{t\in T\cap \F_q}(Z+t)=\sum_{i=0}^5g_iZ^i .
\end{equation}
\begin{lemma}\label{lem:g}
For every five-subset $T$ of $X$, we have $(g_2,g_3)\ne(0,0)$.
\end{lemma}
\begin{proof}
Suppose $g_2=g_3=0$. Choose a finite root $t$ of $g_T$, which has four or five distinct finite roots. Using characteristic two and $g_T(t)=0$, we obtain
\[
 \begin{aligned}
 g_T(Z+t)&=uZ^5+vZ^4+wZ,\\
 u&=g_5,\quad v=g_4+t g_5,\quad w=g_1+t^4g_5=g'_T(t)\ne0 .
 \end{aligned}
\]
Here we used $(Z+t)^5=Z^5+tZ^4+t^4Z+t^5$ and $(Z+t)^4=Z^4+t^4$. After translation, zero is a simple root and there are at least three distinct nonzero roots. Denote the reciprocals of three of them by $y_1,y_2,y_3$. For $i=1,2,3$,
\[
       0=y_i^5g_T(y_i^{-1}+t)=u+vy_i+wy_i^4.
\]
For $j=2,3$, add the equations for $1$ and $j$ and use $y_1^4+y_j^4=(y_1+y_j)^4$ to get
\[
 (y_1+y_j)\bigl(v+w(y_1+y_j)^3\bigr)=0.
\]
Since $y_1+y_j\ne0$ and $w\ne0$, we have $(y_1+y_2)^3=v/w=(y_1+y_3)^3$. As $m$ is odd, $2^m-1\equiv1\pmod3$. Cubing therefore permutes $\F_q$, which gives $y_2=y_3$, a contradiction.
\end{proof}

\begin{lemma}\label{lem:lower}
The code $C(\F_q)$ has minimum distance at least six.
\end{lemma}
\begin{proof}
Suppose that $\cw\in C(\F_q)$ has support contained in a five-subset $T$ and syndrome $\sigma(r,s,e)$. Let $g_T$ be given by~\eqref{eq:g}. Form the matrix whose columns are the coefficient vectors of $g_T(Z)$ and $Zg_T(Z)$ in ascending order,
\[
 M_T=\begin{pmatrix}
 g_0&g_1&g_2&g_3&g_4&g_5&0\\
 0&g_0&g_1&g_2&g_3&g_4&g_5
 \end{pmatrix}^{\T}.
\]
The matrices $H_T^{\T}$ and $M_T$ have sizes $5\times7$ and $7\times2$, respectively. Computing each row from~\eqref{eq:H} gives
\[
 \begin{aligned}
 h(t)^{\T}M_T&=(g_T(t),\,t g_T(t))=(0,0)
                    &&(t\in T\cap\F_q),\\
 h(\infty)^{\T}M_T&=(0,g_5)=(0,0)&&(\infty\in T).
 \end{aligned}
\]
The second line applies only if $\infty\in T$, in which case $\deg g_T=4$. Hence $H_T^{\T}M_T=0$. Since $\cw$ is zero outside $T$, multiplying~\eqref{eq:syndrome} on the right by $M_T$ gives
\[
 \begin{aligned}
 0&=\sigma(r,s,e)M_T=\cw_T H_T^{\T}M_T,\\
 0&=(rg_1+sg_3)+\theta(rg_3+eg_5),\\
 0&=(rg_0+sg_2)+\theta(rg_2+eg_4).
 \end{aligned}
\]
The last two equations split into four equations over $\F_q$ because $1,\theta$ are linearly independent over $\F_q$. Grouping the even and odd subscripts gives
\begin{equation}\label{eq:five}
 \begin{pmatrix}g_0&g_2&g_4\\g_1&g_3&g_5\end{pmatrix}
 \begin{pmatrix}r&0\\s&r\\0&e\end{pmatrix}=0.
\end{equation}
If $e=0$, the second column of~\eqref{eq:five} and Lemma~\ref{lem:g} give $r=0$. The first column then gives $s=0$. Hence $\cw_T H_T^{\T}=0$, and the independence of the five columns of $H_T$ implies $\cw=0$.

If $e\ne0$, then $r\ne0$, since otherwise $g_4=g_5=0$ would contradict $\deg g_T\ge4$. By~\eqref{eq:five},
\[
 \binom{g_0}{g_1}=\frac{s}{r}\binom{g_2}{g_3},\qquad
 \binom{g_4}{g_5}=\frac{r}{e}\binom{g_2}{g_3}.
\]
Substitution into~\eqref{eq:g} yields
\[
 g_T(Z)=(g_2+g_3 Z)\left(\frac{s}{r}+Z^2+\frac{r}{e}Z^4\right).
\]
For $v\in\F_q$ we have $(v^{q/2})^2=v$. Hence
\[
 \frac{s}{r}+Z^2+\frac{r}{e}Z^4
    =\left((s/r)^{q/2}+Z+(r/e)^{q/2}Z^2\right)^2.
\]
The polynomial inside the square has degree two since $r/e\ne0$. This gives a nonconstant square factor of $g_T$, contrary to the distinct linear factors in~\eqref{eq:g}. Thus the only word supported inside any five-subset is zero. Every set of at most five positions extends to a five-subset, so $d\bigl(C(\F_q)\bigr)\ge6$.
\end{proof}
Since $C\subseteq C(\F_q)$, Lemma~\ref{lem:lower} gives $d(C)\ge6$. It remains to determine which six-subsets occur as supports.

\subsection{Characterization of the minimum supports}
For a six-set $S\subset X$, write
\begin{equation}\label{eq:f}
 f_S(Z)=\prod_{t\in S\cap \F_q}(Z+t)
       =a_6Z^6+aZ^5+a_4Z^4+bZ^3+a_2Z^2+cZ+a_0 .
\end{equation}
If $\infty\in S$, then $f_S$ is monic of degree five, so $a_6=0$ and $a=1$. Put $f=(a_0,c,a_2,b,a_4,a,a_6)^{\T}$. By definition,
\[
 h(t)^{\T}f=f_S(t)=0\quad(t\in S\cap\F_q),
 \qquad h(\infty)^{\T}f=a_6=0\quad(\infty\in S).
\]
It follows that $H_S^{\T}f=0$. The row space of $H_S^{\T}$ lies in the hyperplane $\{y\in\F_{q^2}^7:yf=0\}$, which has dimension six since $f\ne0$. The six columns of $H_S$ are independent, so $\rank H_S^{\T}=6$. The two spaces therefore coincide. For every row vector $y\in\F_{q^2}^7$, we have
\begin{equation}\label{eq:criterion}
       \cw_SH_S^{\T}=y\text{ has a solution}\quad\Longleftrightarrow\quad yf=0.
\end{equation}
When a solution exists it is unique, since the six rows of $H_S^{\T}$ are independent.

\begin{lemma}\label{lem:six}
Let $S$ be a six-subset of $X$. Then $S\in\B_6(C)$ if and only if
\begin{equation}\label{eq:test}
        b=0\qquad\text{or}\qquad b\ne0\ \text{ and }\ \Tr(ac/b^2)=0.
\end{equation}
If $b\ne0$ and $S\in\B_6(C)$, exactly one word of $C$ has support $S$.
\end{lemma}
\begin{proof}
By Lemma~\ref{lem:lower}, a nonzero word supported inside $S$ is nonzero at every position of $S$. For each admissible triple $(r,s,e)$,~\eqref{eq:criterion} gives at most one solution of $\cw_SH_S^{\T}=\sigma(r,s,e)$. Since
\[
 \sigma(r,s,e)f=(cr+bs)+\theta(br+ae),
\]
the words with support $S$ correspond bijectively to the nonzero triples satisfying
\begin{equation}\label{eq:two}
 cr+bs=0,\qquad br+ae=0,\qquad \Tr(s)=0,\qquad e\in\F_2 .
\end{equation}
More explicitly, each solution of~\eqref{eq:two} gives a unique $\cw_S$ by~\eqref{eq:criterion}. Extending it by zero outside $S$ gives a word of $C$ by Lemma~\ref{lem:matrix}. Entries $1,3,5$ of~\eqref{eq:syndrome}, indexed from zero, recover $r,s,e$, so distinct triples give distinct words. The zero triple gives precisely the zero word. For a nonzero triple, a zero entry of $\cw_S$ would give $\wt(\cw)\le5$, contradicting Lemma~\ref{lem:lower}.

If $b=0$, the equations reduce to $cr=ae=0$. We may take $r=e=0$ and a nonzero $s\in\ker\Tr$, since $|\ker\Tr|=q/2>1$. If $b\ne0$, solve the second equation for $r$ and substitute into the first to obtain
\[
                r=\frac{a}{b}e,\qquad s=\frac{ac}{b^2}e .
\]
The choice $e=0$ gives only the zero solution. For $e=1$ the triple $(a/b,ac/b^2,1)$ satisfies~\eqref{eq:two} exactly when $\Tr(ac/b^2)=0$. The coefficients of $x^{q-2}$ and $x^{q-4}$ in~\eqref{eq:poly} share the parameter $r$, so eliminating $r$ gives precisely this trace condition.
\end{proof}
Put $\B=\B_6(C)$. For a six-subset $S$, let $f_S$ be as in~\eqref{eq:f}. Since its roots are distinct, $f'_S(Z)=aZ^4+bZ^2+c\ne0$. Thus the three coefficients appearing in~\eqref{eq:test} are exactly the coefficients of $f'_S$.
For a polynomial $f$ of degree at most six with odd-degree coefficients $a,b,c$ as in~\eqref{eq:f}, let $\rho(f)$ count the distinct finite roots of $f'(Z)=aZ^4+bZ^2+c$ in $\F_q$, with one extra root at $\infty$ if $a=0$. This is the projective root count for the homogeneous quartic $aU^4+bU^2V^2+cV^4$.

\begin{lemma}\label{lem:roots}
If $f'\ne0$, then
\[
 \rho(f)=
 \begin{cases}
 1,& b=0,\\
 2,& b\ne0,\ \Tr(ac/b^2)=0,\\
 0,& b\ne0,\ \Tr(ac/b^2)=1.
 \end{cases}
\]
\end{lemma}
\begin{proof}
The finite roots satisfy $aZ^4+bZ^2+c=0$. Squaring permutes $\F_q$, so the substitution $Y=Z^2$ preserves the number of distinct finite roots. Homogenization shows that $\infty$ is a root exactly when $a=0$.

If $b=0$ and $a\ne0$, the equation $Y^2=c/a$ has a unique solution and there is no root at infinity. If $b=a=0$, then $c\ne0$, so the only root is $\infty$. If $b\ne0$ and $a=0$, the single finite solution $Y=c/b$ and the root at infinity give two roots, and $\Tr(ac/b^2)=0$.

Finally, suppose $ab\ne0$. Multiply $aY^2+bY+c=0$ by $a/b^2$ and set $u=aY/b$. Then
\[
 u^2+u=\frac{ac}{b^2},\qquad
 \Tr(u^2+u)=\Tr(u)^2+\Tr(u)=0 .
\]
The binary linear map $u\mapsto u^2+u$ has kernel $\{0,1\}$, so its image has size $q/2$. By the displayed trace calculation the image lies in $\ker\Tr$, which also has size $q/2$. The two sets coincide. A right-hand side of trace zero has exactly two preimages $u$ and $u+1$, whereas a right-hand side of trace one has none.
\end{proof}
Lemmas~\ref{lem:six} and~\ref{lem:roots} give the following equivalence for each six-subset $S$ of $X$,
\begin{equation}\label{eq:rho}
                     S\in\B\quad\Longleftrightarrow\quad\rho(f_S)>0.
\end{equation}

\subsection{The 5-design supported by the additive code}\label{sec:proof}
Fix a five-subset $T$ of $X$ and let $g_T$ be as in~\eqref{eq:g}. For every $x\in X$, including $x\in T$, define
\begin{equation}\label{eq:gx}
 f_x(Z)=\begin{cases}(Z+x)g_T(Z),&x\in \F_q,\\g_T(Z),&x=\infty.\end{cases}
\end{equation}
Each $f_x$ still has a simple finite root. Its derivative is therefore nonzero. Write $a(x),b(x),c(x)$ for the coefficients of $Z^5,Z^3,Z$, respectively. Direct expansion gives
\begin{equation}\label{eq:coeff}
\begin{array}{c|ccc}
      &a(x)&b(x)&c(x)\\ \hline
 x\in \F_q&g_4+xg_5&g_2+xg_3&g_0+xg_1\\
 x=\infty&g_5&g_3&g_1
\end{array}
\end{equation}

\begin{lemma}\label{lem:key}
For every five-set $T$, exactly one $x_0\in X$ satisfies $b(x_0)=0$, and
\begin{equation}\label{eq:rootcount}
                        \sum_{x\in X}\rho(f_x)=q+1 .
\end{equation}
\end{lemma}
\begin{proof}
Equation~\eqref{eq:coeff} gives $b(x)=g_2+xg_3$ at finite points and $b(\infty)=g_3$. If $g_3\ne0$, the only solution is the finite point $x_0=g_2/g_3$. If $g_3=0$, then $g_2\ne0$ by Lemma~\ref{lem:g}, and only $x_0=\infty$ works.

To prove~\eqref{eq:rootcount}, consider the set of ordered pairs
\[
 \mathcal I_T=\{(x,p)\in X^2:p\text{ is a projective root of } f'_x\}.
\]
For fixed $x$, there are $\rho(f_x)$ choices of $p$. Conversely, we show that each fixed $p$ determines exactly one $x$.

For $p\in\F_q$, the product rule applied to~\eqref{eq:gx} gives
\[
 f'_x(p)=
 \begin{cases}
 g_T(p)+(p+x)g'_T(p),&x\in\F_q,\\
 g'_T(p),&x=\infty .
 \end{cases}
\]
If $g'_T(p)\ne0$, then $x=\infty$ does not work and the condition at finite $x$ is a linear equation with nonzero leading coefficient. If $g'_T(p)=0$, then $g_T(p)\ne0$ since all roots of $g_T$ are simple. No finite $x$ works, but $x=\infty$ does.

For $p=\infty$, the condition is $a(x)=0$. If $g_5\ne0$, then $a(\infty)=g_5\ne0$ and $g_4+xg_5=0$ has exactly one solution. If $g_5=0$, then $g_T$ is monic of degree four, so $g_4=1$. No finite point works and only $x=\infty$ remains. Thus the unique $x$ for a fixed $p$ is
\[
 x=\begin{cases}
 p+g_T(p)/g_T'(p),&p\in\F_q,\ g_T'(p)\ne0,\\
 \infty,&p\in\F_q,\ g_T'(p)=0,\\
 g_4/g_5,&p=\infty,\ g_5\ne0,\\
 \infty,&p=\infty,\ g_5=0 .
 \end{cases}
\]
Consequently $|\mathcal I_T|=|X|=q+1$. Comparing with the count for fixed $x$ gives~\eqref{eq:rootcount}.
\end{proof}

\begin{theorem}\label{thm:main}
Let $q=2^m$, where $m\ge5$ is odd. The code $C$ defined in~\eqref{eq:C} is an additive code over $\F_{q^2}$ with parameters
\[
        \bigl(q+1,(q^2)^{q-5},6\bigr)_{q^2}.
\]
Its binary dimension is $2m(q-5)$ and its rate is $(q-5)/(q+1)$. The distinct supports of its minimum-weight codewords form a simple
\[
              5\text{-}\left(q+1,6,\frac{q-8}{2}\right)
\]
design $(X,\B)$ of strength exactly five, invariant under $\mathrm{P}\Gamma\mathrm{L}_2(q)$.
\end{theorem}
\begin{proof}
By Proposition~\ref{prop:scalars}, $C$ is additive and $|C|=Q^{q-5}$. Thus
\[
 \dim_{\F_2} C=\log_2|C|=2m(q-5),\qquad
 \frac{\log_Q|C|}{n}=\frac{q-5}{q+1}.
\]
Lemma~\ref{lem:lower} gives $d(C)\ge6$. We prove equality as part of the design argument.

Fix any five-subset $T$. Initially allow $x$ to range over all of $X$, including the five points of $T$. Let $N$ be the number of points with $\rho(f_x)>0$. By Lemma~\ref{lem:key}, exactly one point $x_0$ satisfies $b(x_0)=0$. Lemma~\ref{lem:roots} assigns a contribution of one to $x_0$, two to each of the other $N-1$ points with a root, and zero to the remaining $q+1-N$ points. Substitution into~\eqref{eq:rootcount} gives
\[
                   1+2(N-1)=q+1,\qquad N=1+q/2 .
\]
We next determine which of the $N$ points already lie in $T$. For each finite $t\in T$, equation~\eqref{eq:gx} gives
\[
 f_t(Z)=(Z+t)^2\prod_{u\in(T\cap\F_q)\setminus\{t\}}(Z+u),
 \qquad f_t'(t)=0.
\]
Thus $t$ contributes to $N$. If $\infty\in T$, then $f_\infty=g_T$ has degree four and $a(\infty)=0$. By definition, $\infty$ is a projective root of $f'_\infty$. Whether or not $\infty\in T$, every point of $T$ is counted in $N$. None gives a six-subset, so exactly five points must be deleted. This leaves
\begin{equation}\label{eq:lambda}
 \lambda=N-5=q/2-4
\end{equation}
choices of $x\notin T$. For each such $x$, equation~\eqref{eq:gx} gives $f_x=f_{T\cup\{x\}}$, including the case $x=\infty$. By~\eqref{eq:rho}, the point $x$ is a completion exactly when $T\cup\{x\}\in\B$. Distinct completions give distinct blocks, and each block $S$ through $T$ recovers the unique point of $S\setminus T$. The count is therefore independent of how many codewords have a given support.

Since $q\ge32$, we have $0<\lambda=(q-8)/2<q-4=n-5$. The lower inequality guarantees a word of weight six, so $d(C)=6$. The upper inequality shows that some six-subsets are absent. A nonempty simple $6$-design of block size six would contain every six-subset. Thus the resulting nontrivial simple design has strength exactly five. Setting $i=0$ in~\eqref{eq:indices} gives
\begin{equation}\label{eq:blocks}
|\B|=\frac{\lambda}{6}\binom n5 .
\end{equation}

Finally we prove invariance under the group action. We use the fractional linear action on the projective line as in Ding, Tang, and Tonchev~\cite{DTT}. Let $\phi_\infty$ be the identity. For $p\in\F_q$, put $\phi_p(t)=1/(t+p)$, with $\phi_p(p)=\infty$ and $\phi_p(\infty)=0$. For a finite $p\in S$, we have $f'_S(p)=\prod_{t\in(S\cap\F_q)\setminus\{p\}}(p+t)\ne0$. If $\infty\in S$, then $a=1$. Thus every projective root of $f'_S$ lies outside $S$.

For finite $p\notin S$, differentiating the product in~\eqref{eq:f} and dividing by $f_S(p)$ gives the sum $\sum_{t\in S\cap\F_q}(p+t)^{-1}$. If $p=\infty\notin S$, all six points are finite and their sum equals the coefficient $a$ of $Z^5$ in $f_S$. Therefore
\begin{equation}\label{eq:phi}
 \sum_{t\in S}\phi_p(t)=
 \begin{cases}
 f'_S(p)/f_S(p),&p\in \F_q,\\
 a,&p=\infty.
 \end{cases}
\end{equation}
By~\eqref{eq:phi}, $p$ is a projective root of $f'_S$ exactly when the sum on the left is zero. For $\gamma\in\PGL_2(q)$, the composition $\phi_{\gamma(p)}\circ\gamma\circ\phi_p^{-1}$ fixes $\infty$. A fractional linear transformation fixing $\infty$ has constant nonzero denominator, so it has the form
\[
 \phi_{\gamma(p)}\circ\gamma\circ\phi_p^{-1}(z)=uz+v,
 \qquad u\in\F_q^\times,\quad v\in\F_q.
\]
In characteristic two we have
\[
 \sum_{t\in S}\phi_{\gamma(p)}(\gamma(t))
    =u\sum_{t\in S}\phi_p(t)+6v=u\sum_{t\in S}\phi_p(t).
\]
Since $u\ne0$, both sides are zero simultaneously. Thus $\gamma$ maps the projective roots of $f'_S$ bijectively onto those of $f'_{\gamma(S)}$. For a field automorphism $\tau$, the identity $\phi_{\tau(p)}(\tau(t))=\tau(\phi_p(t))$ also preserves the zero-sum condition. By~\eqref{eq:rho}, the block set is invariant under $\mathrm{P}\Gamma\mathrm{L}_2(q)$, which is generated by these two types of transformations.
\end{proof}
\begin{corollary}\label{cor:no}
No linear code over any field has a $5$-$(q+1,6,q/2-4)$ design as its family of distinct minimum supports.
\end{corollary}
\begin{proof}
For $v=q+1$ and $\lambda=q/2-4$, we have $v-4=2(\lambda+1)+3$ and $\lambda+1>3$ since $q\ge32$. This contradicts~\eqref{eq:div}.
\end{proof}

The restriction in Corollary~\ref{cor:no} concerns the minimum weight. It uses the independence of every five columns and need not hold for a higher weight.

\begin{example}\label{ex:32}
Let $q=32$ and write $\F_{32}=\F_2[\alpha]$, where $\alpha^5+\alpha^2+1=0$. Then $\F_{1024}=\F_{32}[\theta]$. The code $C$ has parameters $(33,1024^{27},6)_{1024}$ and binary dimension $270$. By Theorem~\ref{thm:main}, its minimum supports form a $5$-$(33,6,12)$ design with $474672$ blocks.
Take $T=\{\infty,0,1,\alpha,1+\alpha\}$ and put $d=\alpha^2+\alpha$. Its finite-root polynomial is $g_T(Z)=Z^4+(1+d)Z^2+dZ$, so $x_0=\infty\in T$. A finite point $x$ gives $a=1$, $b=1+d$, $c=dx$. Solving $\Tr(dx/(1+d)^2)=0$ and removing the four finite points of $T$ gives the following twelve completions, written as powers $\alpha^i$ with
\[
            i\in\{2,4,5,7,10,11,17,19,22,26,28,30\}.
\]

Take $x=\alpha^2$. Then $r=1/(1+d)=\alpha^{20}$ and $s=d\alpha^2/(1+d)^2=\alpha^{30}=d^2+d$, so $\Tr(s)=0$. In the order $S=(\infty,0,1,\alpha,1+\alpha,\alpha^2)$, the unique nonzero word supported on $S$ has the following six entries in $\F_{1024}$.
\begin{equation}\label{eq:word}
 \begin{aligned}
 \cw_S=\bigl(&\alpha^8(1+\theta),\ \alpha^6+\theta\alpha,\
           \alpha^7+\theta\alpha,\\
           &\alpha^{18}+\theta\alpha,\ \alpha^{25}+\theta\alpha,\ \alpha^2\bigr).
 \end{aligned}
\end{equation}
All other entries are zero. For $t\in \F_{32}$, the polynomial $1+(x+t)^{31}$ equals one at $t$ and zero elsewhere on $\F_{32}$. Thus the evaluation polynomial of this word is
\[
 g(x)=\sum_{t\in S\cap \F_{32}}w_t\bigl(1+(x+t)^{31}\bigr).
\]
We can check its high-degree coefficients and the last coordinate using~\eqref{eq:moment}. Direct multiplication gives
\[
 \cw H^{\T}=\cw_S H_S^{\T}
   =(0,\alpha^{20},0,\alpha^{30}+\theta\alpha^{20},0,\theta,0).
\]
The coefficients of $x^{26},x^{28},x^{30}$ are therefore $\theta,\alpha^{30}+\theta\alpha^{20},\alpha^{20}$, respectively, and the coefficient of $x^{25}$ is $w_\infty=\alpha^8(1+\theta)$. Multiplication by $\alpha$ or $\theta$ changes the coefficient of $x^{26}$ to $\alpha\theta$ or $\theta^2$, respectively. Both values lie outside $\{0,\theta\}$, so $\alpha\cw,\theta\cw\notin C$.

We tested~\eqref{eq:test} on all $\binom{33}{6}=1107568$ six-subsets. Each of the $\binom{33}{5}=237336$ five-subsets occurs in exactly $12$ selected blocks. DISCRETA~\cite{Bay} lists $54$ selections of orbits for these parameters under the action of $\mathrm{P}\Gamma\mathrm{L}_2(32)$. Our additive code gives a design with these parameters and this group invariance. We do not classify the listed solutions up to isomorphism.
\end{example}

\subsection{A necessary and sufficient condition for supporting a nontrivial 5-design}\label{sec:uniq}
By Theorem~\ref{thm:main}, the minimum-weight codewords of $C(\F_2)$ support a nontrivial simple $5$-design. We now determine which $\F_2$-subspaces $L$ of $\F_q$ give $C(L)$ this property. We first count the six-subsets for which the equations in~\eqref{eq:two} have a nonzero solution with $e=0$.

\begin{lemma}\label{lem:single}
Put $h=q(q-1)(q-2)(q-8)/720$. Exactly $nh$ blocks $S\in\B$ have $b=0$ in~\eqref{eq:f}. For each $p\in X$, exactly $h$ of these blocks have $p$ as the unique projective root of $f'_S$.
\end{lemma}
\begin{proof}
Count pairs $(S,p)$ with $S\in\B$ and $p$ a projective root of $f'_S$. With $S$ fixed, Lemma~\ref{lem:roots} gives
\[
 \sum_{S\in\B}\rho(f_S)
 =|\{S\in\B:b=0\}|+2|\{S\in\B:b\ne0\}|
 =2|\B|-|\{S\in\B:b=0\}|.
\]
Conversely, fix $p$. By the proof of Theorem~\ref{thm:main}, we have $p\notin S$, and $\phi_p$ maps $X\setminus\{p\}$ bijectively onto $\F_q$. Equation~\eqref{eq:phi} gives a bijection between these $S$ and the six-subsets of $\F_q$ with sum zero. Indeed, taking the inverse image of any such six-subset under $\phi_p$ yields a block by~\eqref{eq:rho}.

For a five-subset $A\subset\F_q$, the sixth element giving sum zero must be $\sum_{t\in A}t$. It already belongs to $A$ if and only if $A$ contains a four-subset of sum zero. That four-subset is unique because the omitted element must equal the sum of $A$.

The sum of three distinct elements differs from each of them, since equality would force the other two to coincide. Each triple therefore has a unique completion to a four-subset of sum zero, and each such four-subset is counted by four triples. There are $\binom q3/4$ such four-subsets. Adjoining any of the remaining $q-4$ elements gives a five-subset that cannot be completed. Every other five-subset has one completion, and each six-subset of sum zero is counted six times. Thus the number of pairs for each fixed $p$ is
\[
 \frac{1}{6}\left(\binom q5-\frac{q-4}{4}\binom q3\right)
   =\frac{q(q-1)(q-2)(q-4)(q-8)}{720}=(q-4)h .
\]
Multiplying by $n$ and comparing the two counts gives
\begin{equation}\label{eq:single}
\begin{aligned}
 |\{S\in\B:b=0\}|
 &=2|\B|-\frac{n}{6}\left(\binom q5-\frac{q-4}{4}\binom q3\right)\\
 &=\frac{nq(q-1)(q-2)(q-8)}{720}=nh ,
\end{aligned}
\end{equation}
where we used $2|\B|=(q-3)nh$ from~\eqref{eq:blocks}. By~\eqref{eq:phi}, a projectivity $\gamma$ takes the root set of $f'_S$ to that of $f'_{\gamma(S)}$. Hence it preserves the property of having exactly one root. Since $\PGL_2(q)$ acts transitively on $X$, each point is the unique root for $nh/n=h$ blocks.
\end{proof}

\begin{theorem}\label{thm:unique}
For every $\F_2$-subspace $L$ of $\F_q$, the code $C(L)$ has minimum distance six. Its distinct minimum supports form a nontrivial $5$-design if and only if $L=\F_2$. Equivalently, $C$ is the unique additive code $E$ with this property in the interval $C(\{0\})\subseteq E\subseteq C(\F_q)$.
\end{theorem}
\begin{proof}
First we justify the reduction to $C(L)$. Uniqueness of interpolation and the coefficient of $x^{q-6}$ in~\eqref{eq:poly} give a well-defined binary linear map
\[
 \eta:C(\F_q)\longrightarrow\F_q,\qquad \cw(g)\longmapsto e.
\]
For every $e\in\F_q$, the word given by $\theta e x^{q-6}$ maps to $e$, so $\eta$ is onto. By definition,
\[
 \ker\eta=C(\{0\}),\qquad
 \eta^{-1}(L)=C(L).
\]
If $C(\{0\})\subseteq E\subseteq C(\F_q)$, put $L=\eta(E)$. Clearly $E\subseteq C(L)$. For any $\cw\in C(L)$ there is $\cy\in E$ with $\eta(\cw)=\eta(\cy)$. Thus $\cw-\cy\in\ker\eta\subseteq E$, so $\cw\in E$. This proves $E=C(L)$.

By Lemma~\ref{lem:single}, there are $nh>0$ blocks with $b=0$. For any such six-subset, taking $r=e=0$ and $s\in\ker\Tr\setminus\{0\}$ gives a nonzero solution of~\eqref{eq:two}. The proof of Lemma~\ref{lem:six} then gives a word of weight six in $C(\{0\})$. Lemma~\ref{lem:lower} and the inclusions of the codes imply
\[
    6\le d\bigl(C(\F_q)\bigr)\le d\bigl(C(L)\bigr)\le d\bigl(C(\{0\})\bigr)=6 .
\]
We distinguish three cases according to $\dim_{\F_2}L$. Every six-subset with $b=0$ is a minimum support for every $L$. For $b\ne0$, the first two equations of~\eqref{eq:two} show that $e=0$ forces $r=s=0$.

\emph{Case 1. $L=\{0\}$.} The $nh$ blocks above are exactly the supports of weight six. Since each block contains six five-subsets, the average number of blocks through a five-subset is
\[
             \frac{6nh}{\binom n5}=\frac{q-8}{q-3}\in(0,1),
\]
In a $5$-design this average must be the integer index of the design, a contradiction.

\emph{Case 2. $\dim_{\F_2}L\ge2$.} Fix any six-subset with $b\ne0$. Replacing $e\in\F_2$ by $e\in L$ in~\eqref{eq:two}, it suffices to find a nonzero $e\in L$ such that
\begin{equation}\label{eq:beta}
                         \Tr(eac/b^2)=0 .
\end{equation}
The map $e\mapsto\Tr(eac/b^2)$ takes values in $\F_2$, so its restriction to $L$ has rank at most one. Its kernel has dimension at least $\dim_{\F_2}L-1\ge1$. Choose a nonzero $e$ in the kernel and set $r=ea/b$ and $s=eac/b^2$. This gives a nonzero solution. Every six-subset is therefore a minimum support, giving the complete design.

\emph{Case 3. $\dim_{\F_2}L=1$.} Write $L=\{0,\beta\}$ for some $\beta\in\F_q^\times$. For $\beta=1$, Theorem~\ref{thm:main} gives the assertion. Suppose $\beta\ne1$. We construct two five-subsets whose numbers of completions sum to $q-4$. Choose $\alpha\in\F_q\setminus\{0,1\}$ and put
\[
 U=\{0,1,\alpha,1+\alpha\},\quad d=\alpha^2+\alpha,\quad h_0=1+d,\quad
 T_y=\{\infty\}\cup(U+y).
\]
Since $\Tr(d)=\Tr(\alpha^2)+\Tr(\alpha)=0$ and $\Tr(1)=1$, we have $h_0\ne0$. Pairing $0,1$ and $\alpha,1+\alpha$ gives
\[
 \begin{aligned}
 g_U(Z)&=(Z^2+Z)(Z^2+Z+d)=Z^4+h_0Z^2+dZ,\\
 g_U(Z+y)&=Z^4+h_0Z^2+dZ+g_U(y).
 \end{aligned}
\]
As $\infty\in T_y$, each possible completion is uniquely of the form $z+y$ with $z\in\F_q\setminus U$. Comparing coefficients of $Z^5,Z^3,Z$ in the product gives
\[
 \begin{aligned}
 f_{T_y\cup\{z+y\}}(Z)&=(Z+z+y)g_U(Z+y),\\
 a&=1,\qquad b=h_0,\\
 c&=g_U(y)+d(z+y)=y^4+h_0y^2+dz .
 \end{aligned}
\]
Dividing $c$ by $h_0^2$ yields
\[
 \frac{ac}{b^2}=\frac{dz}{h_0^2}+u^2+u,\qquad u=\frac{y^2}{h_0}.
\]
Invariance of the trace under squaring and $u^q=u$ give
\[
 \Tr(\beta u^2)=\Tr((\beta u^2)^{q/2})=\Tr(\beta^{q/2}u),
 \qquad(\beta^{q/2}+\beta)^2=\beta+\beta^2\ne0.
\]
Take $u=(\beta^{q/2}+\beta)^{-1}$. Squaring is bijective, so there is a unique $y$ satisfying $y^2=h_0u$. Hence
\[
       \Tr\bigl(\beta(u^2+u)\bigr)=\Tr\bigl((\beta^{q/2}+\beta)u\bigr)=1.
\]
For this $y$, the trace for $T_y$ with the candidate $z+y$ is
\[
 \Tr\!\left(\beta\frac{ac}{b^2}\right)
       =\Tr\!\left(\frac{\beta dz}{h_0^2}\right)+1.
\]
For $T_0$ with candidate $z$, the trace is the first term on the right. Since $b=h_0\ne0$, a nonzero solution requires $e=\beta$. Thus each $z\in\F_q\setminus U$ gives exactly one completion satisfying~\eqref{eq:beta} in the two lists combined. In a $5$-design of index $\lambda'$, each list would contain $\lambda'$ completions, so $2\lambda'=q-4$. Applying~\eqref{eq:indices} to a fixed pair of points gives
\[
           4\lambda'_2=\lambda'\binom{q-1}{3}.
\]
Since $q\equiv0\pmod8$, both $q-1$ and $q-3$ are odd, and $q-2\equiv2\pmod4$. Hence $\binom{q-1}{3}=(q-1)(q-2)(q-3)/6$ is odd. The integrality of $\lambda'_2$ forces $4\mid\lambda'$, whereas $\lambda'=(q-4)/2\equiv2\pmod4$. This contradiction leaves precisely $L=\F_2$.
\end{proof}

\section{Weight Distributions and 5-Designs Supported by the Trace Dual Codes}\label{sec:dual}
Theorem~\ref{thm:main} counts supports. To determine the number of words of weight six we must also count the words on each of these supports. This distinction is essential here, since the multiplicities are not constant.

\subsection{Multiplicities of the minimum supports}
\begin{theorem}\label{thm:mult}
Let $h$ be as in Lemma~\ref{lem:single}. For each $S\in\B$, write $\mu(S)=\mu_C(S)$. Table~\ref{tab:mult} gives the multiplicities and their frequencies.
In particular, the number of words of weight six is
\begin{equation}\label{eq:A6}
                 A_6(C)=\frac{3q^2-5q-7}{2}\,h .
\end{equation}
\end{theorem}
\begin{table}[htbp]
\centering
\caption{Multiplicities of the minimum supports and numbers of blocks}\label{tab:mult}
\begin{tabular}{@{}lrr@{}}
\toprule
Condition on $S\in\B$ & Number of blocks & $\mu(S)$\\
\midrule
$b\ne0$ & $(q-5)(q+1)h/2$ & $1$\\
$b=0,\ ac\ne0$ & $(q-1)h$ & $q/2-1$\\
$b=a=0,\ c\ne0$ & $h$ & $q-1$\\
$b=c=0,\ a\ne0$ & $h$ & $q^2/2-1$\\
\bottomrule
\end{tabular}
\end{table}
\begin{proof}
For $b\ne0$, Lemma~\ref{lem:six} gives multiplicity one. Suppose $b=0$. Since $f'_S\ne0$, the coefficients $a,c$ cannot both be zero. Equation~\eqref{eq:two} reduces to $cr=0$ and $ae=0$, and $s$ ranges independently over $\ker\Tr$. Thus $c\ne0$ forces $r=0$, whereas $c=0$ allows all $q$ values of $r$. Similarly, $a\ne0$ forces $e=0$, whereas $a=0$ allows $e=0,1$. By the proof of Lemma~\ref{lem:six}, the admissible triples correspond bijectively to the words with support contained in $S$. Including the zero triple and multiplying the numbers of choices for $r,s,e$ in that order gives
\[
 \mu(S)+1=
 \begin{cases}
 1\cdot(q/2)\cdot1=q/2,& ac\ne0,\\
 1\cdot(q/2)\cdot2=q,& a=0,\ c\ne0,\\
 q\cdot(q/2)\cdot1=q^2/2,& c=0,\ a\ne0 .
 \end{cases}
\]
Each row includes the zero triple exactly once. Subtracting one gives the last three multiplicities in Table~\ref{tab:mult}.

By Lemma~\ref{lem:single}, $nh$ blocks have $b=0$. Among them, the unique root is $\infty$ if $a=0$, and $0$ if $c=0$. These cases contribute $h$ blocks each. The remaining $(q-1)h$ blocks have $ac\ne0$. By~\eqref{eq:blocks}, the number of blocks with $b\ne0$ is
\[
       |\B|-nh=\frac{q-3}{2}nh-nh=\frac{(q-5)(q+1)}2 h .
\]
Summing the multiplicities in~\eqref{eq:count} gives
\[
\begin{aligned}
 A_6(C)&=h\left(\frac{(q-5)(q+1)}{2}+(q-1)\left(\frac q2-1\right)
                  +(q-1)+\frac{q^2}{2}-1\right)\\
       &=\frac{3q^2-5q-7}{2}\,h .
\end{aligned}
\]
\end{proof}

\begin{corollary}\label{cor:weighted}
For each five-subset $T\subset X$, let
\[
     N(T)=|\{\cw\in C:\wt(\cw)=6,\ T\subseteq\supp(\cw)\}|.
\]
Put $\lambda=(q-8)/2$ and $h=q(q-1)(q-2)(q-8)/720$. As $T$ ranges over all five-subsets of $X$, the values of $N(T)$ and their frequencies are given below.
\[
\begin{array}{lc}
\toprule
 N(T)&\text{Number of five-subsets}\\
\midrule
 \lambda &\binom{q+1}{5}-6(q+1)h\\
 \lambda+q/2-2 &6(q-1)h\\
 \lambda+q-2 &6h\\
 \lambda+q^2/2-2 &6h\\
\bottomrule
\end{array}
\]
Consequently, counting one block for each minimum-weight codeword does not yield a $5$-design.
\end{corollary}
\begin{proof}
By Theorem~\ref{thm:main}, exactly $\lambda$ distinct blocks contain $T$. Hence
\[
 N(T)=\sum_{\substack{S\in\B\\ T\subseteq S}}\mu(S).
\]
By Lemma~\ref{lem:key}, the only $x\in X$ with $b(x)=0$ is $x_0$. If $x_0\in T$, it cannot be a completion. All $\lambda$ blocks through $T$ then have $b\ne0$, so $N(T)=\lambda$ by Table~\ref{tab:mult}. If $x_0\notin T$, Lemma~\ref{lem:six} guarantees that $S=T\cup\{x_0\}$ is a block. It is the only block through $T$ with $b=0$. The other $\lambda-1$ blocks all have multiplicity one. Thus
\[
                   N(T)=\lambda-1+\mu(S).
\]

Each block with $b=0$ contains six five-subsets, and no two such blocks contain the same five-subset. Multiplying the numbers of blocks in the last three rows of Table~\ref{tab:mult} by six gives the frequencies of the last three values of $N(T)$, respectively. The number of remaining five-subsets is
\[
 \binom{q+1}{5}-6(q+1)h
   =\frac{5}{q-3}\binom{q+1}{5}>0.
\]
Since $q\ge32$, the four values are distinct and each occurs. This completes the proof.
\end{proof}

For $q=32$, Lemma~\ref{lem:single} gives $h=992$. The $474672$ blocks of Example~\ref{ex:32} account for $1440880$ minimum-weight codewords as follows.
\[
 \begin{array}{c|rrrr|r}
 \mu(S)&1&15&31&511&\text{Total}\\\hline
 \text{Supports}&441936&30752&992&992&474672\\
 \text{Words}&441936&461280&30752&506912&1440880
 \end{array}
\]

Corollary~\ref{cor:weighted} gives the following comparison between the number of distinct supports containing a five-subset $T$ and the number of codewords of weight six covering $T$.
\[
 \begin{array}{c|rrrr}
 \text{Distinct supports containing }T&12&12&12&12\\
 \text{Codewords of weight six covering }T&12&26&42&522\\ \hline
 \text{Number of five-subsets}&40920&184512&5952&5952
 \end{array}
\]
For the five-subset in Example~\ref{ex:32}, we have $x_0=\infty\in T$, so each of the $12$ supports has multiplicity one. If a block containing $T$ has multiplicity $511$, then the other $11$ blocks each support a single codeword, giving $N(T)=511+11=522$. Summing over all five-subsets gives
\[
 12\cdot40920+26\cdot184512+(42+522)\cdot5952
    =6\cdot1440880,
\]
as each codeword of weight six has exactly six five-subsets in its support.

\begin{corollary}\label{cor:TD}
The blocks $S\in\B$ with $\mu(S)>1$ form a $4$-$(q+1,6,(q-8)/2)$ design isomorphic to the minimum support design of the BCH code of Tang and Ding~\cite{TD}.
\end{corollary}
\begin{proof}
By Lemma~\ref{lem:six} and Table~\ref{tab:mult}, these supports are exactly the six-subsets $S$ for which $b=0$ in~\eqref{eq:f}. Tang and Ding~\cite{TD} characterize their blocks as the six-subsets of $U_{q+1}=\{u\in\F_{q^2}:u^{q+1}=1\}$ on which the third elementary symmetric polynomial vanishes.

Define $\psi(t)=(t+\theta)/(t+\theta^q)$ for $t\in\F_q$ and $\psi(\infty)=1$. This fractional linear map is injective since $\theta+\theta^q=1$. As $\psi(t)^q=\psi(t)^{-1}$, it maps $X$ bijectively onto $U_{q+1}$. For every six-subset $S$ of $X$, we have
\[
 (Z+1)^6 f_S\!\left(\frac{\theta^q Z+\theta}{Z+1}\right)
 =\left(\prod_{t\in S\cap\F_q}(t+\theta^q)\right)
   \prod_{u\in\psi(S)}(Z+u).
\]
If $\infty\in S$, the extra factor $Z+1$ on the left corresponds to $\psi(\infty)=1$. For $0\le i\le6$ with $i\ne3$, the polynomial $(\theta^q Z+\theta)^i(Z+1)^{6-i}$ is a fourth power of a linear polynomial times a quadratic. In characteristic two its coefficient of $Z^3$ is zero. For $i=3$ this coefficient is $(\theta^q+\theta)^3=1$. Thus the coefficient of $Z^3$ on the left is $b$, while on the right it is a nonzero scalar times the third elementary symmetric polynomial on $\psi(S)$. Hence $\psi$ gives the required isomorphism.
\end{proof}

\subsection{Trace dual codes and their 5-designs}
Let $D=C^{\perp_{\rm tr}}$ be the trace dual in~\eqref{eq:trdual}, and put $\Bc=\{X\setminus S:S\in\B\}$. Since $|C|=Q^{n-6}$, we have $|D|=Q^6$.
By the definition of dual bases in Lidl and Niederreiter~\cite[Ch.~2]{LN}, it suffices to compute relative traces of the products of the basis elements. Since $\theta^q=\theta+1$ and $\theta^3=1$,
\[
 \begin{pmatrix}
  \Tr_{\F_{q^2}/\F_q}(\theta^2)&\Tr_{\F_{q^2}/\F_q}(1)\\
  \Tr_{\F_{q^2}/\F_q}(\theta^3)&\Tr_{\F_{q^2}/\F_q}(\theta)
 \end{pmatrix}
 =\begin{pmatrix}1&0\\0&1\end{pmatrix}.
\]
Thus the basis dual to $(1,\theta)$ under the relative trace pairing is $(\theta^2,1)$. In particular, for any $u,v,u',v'\in\F_q$ we have
\begin{equation}\label{eq:dualbasis}
 \begin{aligned}
 \Tr_{\F_{q^2}/\F_q}\bigl((u+\theta v)(\theta^2u'+v')\bigr)
   &=\Tr_{\F_{q^2}/\F_q}\bigl(\theta^2uu'+uv'+vu'+\theta vv'\bigr)\\
   &=uu'+vv'.
 \end{aligned}
\end{equation}

\begin{theorem}\label{thm:dual}
The trace dual $D$ is an additive code over $\F_{q^2}$ with length $n$, size $Q^6$, binary dimension $12m$ and minimum distance $n-6=q-5$. Both $C$ and $D$ are near-MDS. The scalars preserving $D$ form precisely $\F_2$. Its distinct minimum supports form the simple design
\[
            5\text{-}\left(n,n-6,\frac{\lambda}{6}\binom{n-6}{5}\right)
            \quad\text{on }(X,\Bc).
\]
For $S\in\B$ the multiplicity of $X\setminus S$ in $D$ is $\mu(S)$. No linear code over a field has $\Bc$ as its family of distinct minimum supports.
\end{theorem}
\begin{proof}
For $p=(p_0,\ldots,p_6)$ and $z=(z_0,\ldots,z_6)$ in $\F_q^7$, put $\cy=(\theta^2p+z)H$. If $\cw H^{\T}=\sigma(r,s,e)$, then~\eqref{eq:dualbasis} gives
\[
 \begin{aligned}
 \langle\cw,\cy\rangle_{\rm tr}
   &=\Tr_{\F_{q^2}/\F_2}\bigl(\sigma(r,s,e)(\theta^2p+z)^{\T}\bigr)\\
   &=\Tr\bigl(r(p_1+z_3)+s p_3+e z_5\bigr).
 \end{aligned}
\]
Taking $f=0$ in~\eqref{eq:poly} shows that every admissible triple $r,s,e$ occurs. Setting two parameters equal to zero and varying the third in turn gives the orthogonality conditions
\[
 \begin{aligned}
  \Tr(r(p_1+z_3))=0\quad(\forall r\in\F_q)
     &\iff p_1=z_3,\\
  \Tr(s p_3)=0\quad(\forall s\in\ker\Tr)
     &\iff p_3\in\F_2,\\
  \Tr(e z_5)=0\quad(\forall e\in\F_2)
     &\iff \Tr(z_5)=0.
 \end{aligned}
\]
For the first equivalence, if $p_1+z_3\ne0$, taking $r=(p_1+z_3)^{-1}$ contradicts $\Tr(1)=1$. For the second, $\Tr(xy)$ is a nondegenerate binary bilinear form on $\F_q$. Since $\dim_{\F_2}\ker\Tr=m-1$, its orthogonal complement has binary dimension one. It contains $1$ and hence equals $\F_2$. For the third condition it suffices to take $e=1$. Conversely, the three conditions make the pairing zero for all triples. We obtain
\begin{equation}\label{eq:D}
 D=\left\{(\theta^2p+z)H:p,z\in \F_q^7,\quad
                p_1=z_3,\quad p_3\in\F_2,\quad \Tr(z_5)=0\right\}.
\end{equation}
To verify that~\eqref{eq:D} exhausts the dual code, choose $z$ first. There are $q/2$ choices for $z_5$ and $q$ choices for each of the other six entries. Given $z$, the entry $p_1$ is determined, $p_3$ has two choices, and the other five entries are arbitrary. The full row rank of $H$ and the basis $(\theta^2,1)$ ensure that distinct pairs $(p,z)$ give distinct vectors. Their number is
\[
 (q^5\cdot2)(q^6\cdot q/2)=q^{12}=Q^6=|D|.
\]
The right-hand side of~\eqref{eq:D} is contained in $D$, so equality of sizes proves the assertion. In particular, $\dim_{\F_2}D=12m$. A word zero on a seven-subset $J$ satisfies $(\theta^2p+z)H_J=0$. Since $H_J$ is invertible, $\theta^2p+z=0$, and the word is zero. Therefore $d(D)\ge n-6$.

We next compare the two codes on a fixed coordinate set. Let $\pi_S$ retain the coordinates in $S\subseteq X$. For a vector $\mathbf v$ on $S$, let $\widetilde{\mathbf v}$ denote its extension by zeros outside $S$. By~\eqref{eq:trdual},
\[
 \begin{aligned}
 \widetilde{\mathbf v}\in C=D^{\perp_{\rm tr}}
 &\iff\langle\widetilde{\mathbf v},\cy\rangle_{\rm tr}=0
       \quad(\forall\cy\in D)\\
 &\iff\langle\mathbf v,\pi_S\cy\rangle_{\rm tr}=0
       \quad(\forall\cy\in D)\\
 &\iff\mathbf v\in(\pi_S D)^{\perp_{\rm tr}} .
 \end{aligned}
\]
Zero extension and restriction are inverse maps here. Thus the number of such words in $C$ equals the size of $(\pi_S D)^{\perp_{\rm tr}}$. Applying the dual size formula of Section~\ref{sec:pre} on $|S|$ coordinates gives the first equality below. The second follows because every fiber of $\pi_S:D\to\pi_S D$ has size $|\ker(\pi_S|_D)|$.
\begin{equation}\label{eq:projection}
 \begin{aligned}
  |\{\cw\in C:\supp(\cw)\subseteq S\}|&=Q^{|S|}/|\pi_S D|,\\
  |\{\cy\in D:\pi_S\cy=0\}|&=Q^6/|\pi_S D|.
 \end{aligned}
\end{equation}
For $|S|=6$ the two right-hand sides coincide. Each set on the left contains the zero word. After removing it from the first set, every remaining word has support exactly $S$ since $d(C)=6$. In the second set no nonzero word can have another zero outside $S$, since $d(D)\ge n-6$. Its support is therefore exactly $X\setminus S$. Consequently
\begin{equation}\label{eq:multdual}
     |\{\cy\in D:\supp(\cy)=X\setminus S\}|
       =|\{\cw\in C:\supp(\cw)=S\}|.
\end{equation}
Choose $S\in\B$ by Theorem~\ref{thm:main}. The right-hand side of~\eqref{eq:multdual} is positive, so a dual word of weight $n-6$ exists. Together with the lower bound this gives $d(D)=n-6$. Varying $S$ over all six-subsets yields $\B_{n-6}(D)=\Bc$ and equality of the multiplicities on complementary supports.

The dimensions measured in alphabet symbols are the integers $n-6$ and $6$, and the two Singleton defects are
\[
 \begin{aligned}
 n+1-\log_Q|C|-d(C)&=n+1-(n-6)-6=1,\\
 n+1-\log_Q|D|-d(D)&=n+1-6-(n-6)=1.
 \end{aligned}
\]
Since both dimensions are at least two, it follows from~\cite[Thm.~4.5]{Cruz} that $C$ and $D$ are near-MDS. Equation~\eqref{eq:multdual} is the specialization of~\cite[Thm.~5.3]{Cruz} to this construction.

To compute the index of the complementary design, fix a five-subset $T$. The condition $T\subseteq X\setminus S$ is equivalent to $S\cap T=\varnothing$. There are $\binom5i$ subsets of size $i$ in $T$, each contained in $\lambda_i$ blocks. Inclusion--exclusion gives the number of blocks through $T$ as
\[
 |\{S\in\B:S\cap T=\varnothing\}|
       =\sum_{i=0}^5(-1)^i\binom5i\lambda_i ,
\]
where $\lambda_i$ refers to $(X,\B)$. This number is independent of $T$. Since $|\Bc|=|\B|$, equation~\eqref{eq:blocks} gives the index of the complementary design as
\[
        \frac{|\B|\binom{n-6}{5}}{\binom n5}
              =\frac{\lambda}{6}\binom{n-6}{5}.
\]
For every $\beta\in\F_{q^2}$, moving the scalar from the second entry of the pairing to the first gives
\[
 \beta D\subseteq D
 \iff \langle\cw,\beta\cy\rangle_{\rm tr}=0
      \ \ (\forall\cw\in C,\ \forall\cy\in D)
 \iff \beta C\subseteq D^{\perp_{\rm tr}}=C .
\]
By Proposition~\ref{prop:scalars}, this is equivalent to $\beta\in\F_2$.

Finally, suppose a linear code $E$ over a field has $\Bc$ as its collection of minimum supports. Then $d(E)=n-6$, so every nonzero word has at most six zero positions. Fix a five-subset $T$ and put $E(T)=\{\cw\in E:w_t=0\ \text{for all }t\in T\}$. By Theorem~\ref{thm:main},
\[
 \lambda=|\{x\in X\setminus T:T\cup\{x\}\in\B\}|.
\]
The right-hand side also counts the distinct zero sets of size six of nonzero words in $E(T)$. If $\dim E(T)\ge2$, then for each $x\notin T$ the map $\cw\mapsto w_x$ on $E(T)$ has kernel of dimension at least $\dim E(T)-1\ge1$. Any nonzero word in this kernel has exactly $T\cup\{x\}$ as its zero set. All $n-5$ candidates work, so $\lambda=n-5$. If $\dim E(T)\le1$, the space either has no nonzero words or all nonzero words are proportional. They yield at most one zero set of size six, so $\lambda\le1$. Both cases contradict $1<\lambda<n-5$.
\end{proof}

\subsection{Weight distributions of the two additive codes}
By Theorem~\ref{thm:dual}, the minimum distances of the two codes sum to $n$, and both dimensions in alphabet symbols are integral. By de la Cruz et al.~\cite[Thm.~3.6]{Cruz}, the parameters and the number of minimum-weight words determine the weight distribution of each code in this case. Equation~\eqref{eq:multdual} gives $A_{n-6}(D)=A_6(C)$, and Theorem~\ref{thm:mult} gives the common value explicitly. We derive the formulas for our parameters directly from~\eqref{eq:projection}.
\begin{theorem}\label{thm:dist}
Put $A=A_6(C)$ as in~\eqref{eq:A6}. For $6\le w\le n$,
\begin{equation}\label{eq:wc}
 A_w(C)=(-1)^{w-6}\binom{n-6}{w-6}A
     +\binom nw\sum_{i=7}^{w}(-1)^{w-i}\binom wi(Q^{i-6}-1).
\end{equation}
For $0\le j\le6$,
\begin{equation}\label{eq:wd}
 A_{n-j}(D)=(-1)^{6-j}\binom6j A
   +\binom nj\sum_{i=j}^{5}(-1)^{i-j}\binom{n-j}{i-j}(Q^{6-i}-1).
\end{equation}
Both codes have one zero word. All other frequencies are zero, and empty sums are zero.
\end{theorem}
\begin{proof}
For an $i$-subset $S\subseteq X$, write
\[
 \begin{aligned}
 B(S)&=|\{\cw\in C\setminus\{0\}:\supp(\cw)\subseteq S\}|,\\
 Z(S)&=|\{\cy\in D\setminus\{0\}:\pi_S\cy=0\}|.
 \end{aligned}
\]
We first determine these counts. We then use inclusion--exclusion to count words with a prescribed support or a prescribed set of zero positions.

If $i\le5$, the minimum distance of $C$ gives $B(S)=0$. The first line of~\eqref{eq:projection} yields $|\pi_S D|=Q^i$. Substitution into the second line and removal of the zero word give $Z(S)=Q^{6-i}-1$.

If $i=6$, equation~\eqref{eq:multdual} gives $B(S)=Z(S)=\mu_C(S)$, where we put $\mu_C(S)=0$ for $S\notin\B$.

If $i\ge7$, a nonzero word of $D$ has at most six zero positions, so $Z(S)=0$. Since $\rank H_S=7$, the linear map
\[
 \F_{q^2}^{\,i}\longrightarrow\F_{q^2}^{\,7},
 \qquad \cw_S\longmapsto\cw_S H_S^{\T}
\]
is onto and its kernel has dimension $i-7$. Each right-hand side has exactly $Q^{i-7}$ preimages. By Lemma~\ref{lem:matrix}, distinct admissible triples give distinct right-hand sides $\sigma(r,s,e)$, of which there are $q(q/2)2=Q$. Thus $B(S)=Q\cdot Q^{i-7}-1=Q^{i-6}-1$. We have proved
\[
 \begin{array}{c|ccc}
   & i\le5 & i=6 & i\ge7\\ \hline
 B(S)&0&\mu_C(S)&Q^{i-6}-1\\
 Z(S)&Q^{6-i}-1&\mu_C(S)&0
 \end{array}
\]
\emph{Weight distribution of the original code.} Fix a $w$-subset $W$ with $6\le w\le n$. A nonzero word of actual support $R\subseteq W$ contributes $\sum_{R\subseteq S\subseteq W}(-1)^{w-|S|}$ to the first sum below. This is one when $R=W$ and zero otherwise by the binomial theorem. Hence
\[
 \begin{aligned}
 |\{\cw\in C:\supp(\cw)=W\}|
 &=\sum_{S\subseteq W}(-1)^{w-|S|}B(S)\\
 &=(-1)^{w-6}\!\!\sum_{\substack{S\subseteq W\\|S|=6}}\!\mu_C(S)
   +\sum_{i=7}^{w}(-1)^{w-i}\binom wi(Q^{i-6}-1).
 \end{aligned}
\]
Sum over all $W$. Each six-subset $S$ is contained in $\binom{n-6}{w-6}$ such sets, so
\[
 \sum_{|W|=w}\ \sum_{\substack{S\subseteq W\\|S|=6}}\mu_C(S)
   =\binom{n-6}{w-6}\sum_{|S|=6}\mu_C(S)
   =\binom{n-6}{w-6}A .
\]
The other term is independent of $W$. Multiplying it by $\binom nw$ yields~\eqref{eq:wc}.

\emph{Weight distribution of the trace dual.} Fix a $j$-subset $J$ with $0\le j\le6$. We now sum over supersets of $J$. A nonzero word with zero set $R\supseteq J$ contributes $\sum_{J\subseteq S\subseteq R}(-1)^{|S|-j}$, which is one if $R=J$ and zero otherwise. Hence
\[
 \begin{aligned}
 |\{\cy\in D:\supp(\cy)=X\setminus J\}|
 &=\sum_{S\supseteq J}(-1)^{|S|-j}Z(S)\\
 &=(-1)^{6-j}\!\!\sum_{\substack{S\supseteq J\\|S|=6}}\!\mu_C(S)
  +\sum_{i=j}^{5}(-1)^{i-j}\binom{n-j}{i-j}(Q^{6-i}-1).
 \end{aligned}
\]
Every six-subset contains $\binom6j$ subsets of size $j$, so
\[
 \sum_{|J|=j}\ \sum_{\substack{S\supseteq J\\|S|=6}}\mu_C(S)
   =\binom6j\sum_{|S|=6}\mu_C(S)=\binom6j A .
\]
The other term is the same for all $\binom nj$ choices of $J$, giving~\eqref{eq:wd}. Both counts excluded the zero word, so we add $A_0(C)=A_0(D)=1$.
\end{proof}

For $q=32$ the trace dual has parameters $(33,1024^6,27)_{1024}$ and supports a $5$-$(33,27,161460)$ design.
Substituting $n=33$, $Q=1024$, and $A=1440880$ into~\eqref{eq:wd} gives the following weight distribution of the trace dual $D$.
\[
 \begin{array}{cr@{\qquad}cr}
 \toprule
 w&A_w(D)&w&A_w(D)\\
 \midrule
 0 &1           &30&5689103759968\\
 27&1440880     &31&563222173106256\\
 28&234149448   &32&36011017227607383\\
 29&41715328560 &33&1116341534151454480\\
 \bottomrule
 \end{array}
\]
The frequencies sum to $2^{60}$. In particular, $A_{27}(D)=A_6(C)$, in agreement with~\eqref{eq:multdual}.

\begin{example}\label{ex:128}
Let $m=7$. Then $q=128$ and $Q=16384$. By Theorems~\ref{thm:main} and~\ref{thm:dual}, the parameters of $C$ and $D$ are
\[
  (129,16384^{123},6)_{16384}
  \quad \text{and}\quad
  (129,16384^6,123)_{16384}.
\]
Their minimum-weight codewords support a $5$-$(129,6,60)$ design and a $5$-$(129,123,2160713940)$ design, respectively. Table~\ref{tab:mult} and~\eqref{eq:multdual} give
\[
\begin{aligned}
 |\B|&=2\,752\,344\,000,\\
 A_6(C)&=A_{123}(D)=8\,279\,221\,440 .
\end{aligned}
\]
\end{example}

Finally, we check the distributions by the MacWilliams identity. See MacWilliams~\cite{Mac} for the classical identity and Huffman~\cite{Huff} for codes linear over a subfield. Write $W_E(z)=\sum_{w=0}^n A_w(E)z^w$. For $q=32$ and $q=128$, substitution of~\eqref{eq:wc} and~\eqref{eq:wd} gives equal coefficients of $z^0,\ldots,z^n$ on the two sides of the following identity.
\[
    |D|W_C(z)=(1+(Q-1)z)^n
    W_D\left(\frac{1-z}{1+(Q-1)z}\right).
\]

\section{Conclusion}\label{sec:end}
By Theorems~\ref{thm:main} and~\ref{thm:dual}, for each odd $m\ge5$ and $q=2^m$, the near-MDS additive code $C$ has parameters $(q+1,(q^2)^{q-5},6)_{q^2}$ and supports a $5$-$(q+1,6,(q-8)/2)$ design. The block size stays fixed at six while the number of points grows without bound. The resulting designs are therefore pairwise nonisomorphic.

Theorem~\ref{thm:unique} shows that within the family $C(L)$ considered here, precisely $L=\F_2$ yields a nontrivial $5$-design on the minimum supports. By Theorem~\ref{thm:mult} and Corollary~\ref{cor:weighted}, every five-subset lies in $(q-8)/2$ distinct minimum supports, yet the number of minimum-weight codewords covering it takes four different values. Counting one block for each word therefore loses the $5$-design property. By Corollary~\ref{cor:TD}, the supports of multiplicity greater than one recover the Tang--Ding $4$-design up to isomorphism. Theorems~\ref{thm:dual} and~\ref{thm:dist} give the complementary design supported by the trace dual and the weight distributions of both codes.

\begingroup
\linespread{1.09}\selectfont
\small
\section*{Declaration of Generative AI Use}
The authors used AI to help refine the English throughout the manuscript, and verify the numerical examples.
The authors assume full responsibility for the accuracy of all statements, the validity of all proofs, and all claims of originality.

\endgroup
\end{document}